\documentclass[conference]{IEEEtran}
\usepackage{cite}
\usepackage{amsmath,amssymb,amsfonts,bm}
\usepackage{algorithmic}
\usepackage{graphicx}
\usepackage{textcomp}
\usepackage{xcolor}
\def\BibTeX{{\rm B\kern-.05em{\sc i\kern-.025em b}\kern-.08em
    T\kern-.1667em\lower.7ex\hbox{E}\kern-.125emX}}

\usepackage{physics}
\usepackage{booktabs}
\usepackage{comment}
\usepackage{url}
\usepackage{multirow}
\usepackage{cite}
\begin{document}

\title{Hypothesis Clustering and Merging with Metadata Token for Recognizing Real Multi-talker Speech}

\author{
\IEEEauthorblockN{
Osamu Take\IEEEauthorrefmark{1}, 
Yosuke Kashiwagi\IEEEauthorrefmark{1}, 
Hayato Futami\IEEEauthorrefmark{1}, 
Alkis Koudounas\IEEEauthorrefmark{1}, \\ 
Emiru Tsunoo\IEEEauthorrefmark{1},
Siddhant Arora\IEEEauthorrefmark{2}, 
Shinji Watanabe\IEEEauthorrefmark{2}
}
\vspace{2mm}
\IEEEauthorblockA{
\IEEEauthorrefmark{1}\textit{Sony Group Corporation} Tokyo, Japan \\
\IEEEauthorrefmark{2}\textit{Carnegie Mellon University}, Pittsburgh, USA
}
\vspace{2mm}
\IEEEauthorblockA{
\texttt{\url{Osamu.A.Take@sony.com}}
}
}

\maketitle

\begin{abstract}
Real-world multi-talker automatic speech recognition (MT-ASR) remains an open challenge. Hypothesis clustering and merging (HCM) has shown strong promise for MT-ASR for simulated mixtures, but prior work has not adapted HCM to real-world speech mixtures due to the requirement of unmixed single-speaker sources during training. Furthermore, training on multiple real-world corpora is necessary to cover a wide range of speakers and acoustic environments.
However, differences in recording conditions, conversation scenarios, and transcription annotation granularity can induce dataset-specific biases.
Therefore, we propose the extension of HCM with metadata token prefixing (MTP), which prepends a categorical token encoding the data source to the output sequence. This explicit modeling is designed to improve real-world MT-ASR by mitigating biases from dataset-specific differences, such as recording environments and enrollment extraction protocols.
At the same time, it maintains output flexibility across transcription standards, such as whether to include fillers.
Under the NOTSOFAR-1 challenge text-normalization setup, proposed HCM-MTP achieves relative word error rate reductions of 25.8\% on AMI, 21.6\% on NOTSOFAR-1, and 14.3\% on ICSI compared with baseline HCM.
Additional evaluations with different text normalization schemes suggest that HCM-MTP improvements also hold for transcription faithful to the requirements of various downstream applications. These include linguistic analysis of meeting contents and general conversation analysis.
\end{abstract}

\begin{IEEEkeywords}
Multi-talker automatic speech recognition, overlapped speech recognition, hypothesis clustering and merging
\end{IEEEkeywords}

\section{Introduction}

Multi-talker automatic speech recognition (MT-ASR) is a key challenge for analyzing conversational speech, such as meetings and everyday conversations~\cite{chime6, m2met, notsofar1, cornell26chime}. 
MT-ASR systems aim to transcribe the speech of all speakers present in such speech mixtures, which often contain overlapping utterances~\cite{cetin06_interspeech} from multiple speakers.
This nature, not modeled by conventional single-speaker ASR, increases the complexity of the task.
In addition, spontaneous speaking styles, including backchannels~\cite{backchannels} and fillers~\cite{using-uh-and-um}, are important aspects of MT-ASR outputs in conversational scenarios.
They frequently occur in multi-party conversations and facilitate natural interactions~\cite{using-uh-and-um,turn-taking,siddhant-turntaking}. Furthermore, these spontaneous speech elements have played an important role in conversation analysis~\cite{convanalysis-2}, clinical evaluation~\cite{clinical}, and response generation of conversational AI~\cite{fujie05_interspeech,siddhant-turntaking}. For these downstream use cases in both dyadic and multi-party scenarios~\cite{ganesh-etal-2023-survey}, MT-ASR systems should provide faithful transcripts that preserve such conversational elements when those elements are relevant to the intended purpose.

End-to-end MT-ASR~\cite{settle2018icassp, seki-etal-2018-purely, e2emtasr-survey} has become a promising direction to gain performance.
Compared with cascaded systems of speech separation and single-speaker ASR, end-to-end approaches are less prone to error propagation between modules and suboptimality~\cite{kanda2021asru_c}.
End-to-end approaches can be categorized into reference-based and reference-free methods.
Reference-based MT-ASR~\cite{delcroix2018icassp, zhang2023icassp, polok2026csl} conditions recognition on speaker information enrollment, such as speaker embeddings~\cite{delcroix2018icassp, zhang2023icassp} and speaker diarization labels~\cite{polok2026csl, polok2026sedicow}, to focus on a specific speaker. The success of this approach, however, relies on the preparation of speaker enrollment. This preparation stage requires an additional inference path, which limits use cases in real-world scenarios. 
Reference-free MT-ASR can mitigate these issues by recognizing all speakers without speaker enrollment. 

For reference-free MT-ASR, permutation invariant training (PIT)~\cite{seki-etal-2018-purely, chang20icassp}, serialized output training (SOT)~\cite{kanda20binterspeech, kanda22interspeech, subramanian25binterspeech}, and more recently, hypothesis clustering and merging (HCM)~\cite{hcm} have been proposed. PIT considers all permutations of per-speaker hypotheses to disambiguate the assignment between hypotheses and references during training~\cite{yu2017icassp}. 
This approach rapidly increases computational cost as the number of speakers grows. SOT avoids permutation handling by concatenating transcriptions of all speakers into a single sequence in a first-in-first-out manner. 
However, it struggles with long output sequences when the number of speakers increases. 
In fact, real-world recordings include multiple speakers within a single segment (e.g., more than five speakers in 4.6\% of 30-second segments~\cite{plaquet2025arxiv}). Therefore, SOT becomes inefficient in these scenarios due to the increased output sequence length.
HCM addresses these issues by redundantly generating multiple hypotheses, each transcribing an individual speaker's speech.
It then merges these hypotheses with similar textual outputs to obtain the final multi-speaker transcription.
Because of this design, the output length of the HCM decoder does not depend on the number of speakers. 
Moreover, HCM has empirically shown superior performance in reference-free MT-ASR to PIT and SOT~\cite{hcm}.

Despite these advantages, the applicability of HCM to realistic multi-talker speech remains underexplored. 
The previous study~\cite{hcm} did not incorporate real-world speech mixtures into training data, since it assumed access to single-speaker utterances for speaker information preparation during training.
\begin{figure*}[t]
  \centering
  \includegraphics[width=\linewidth]{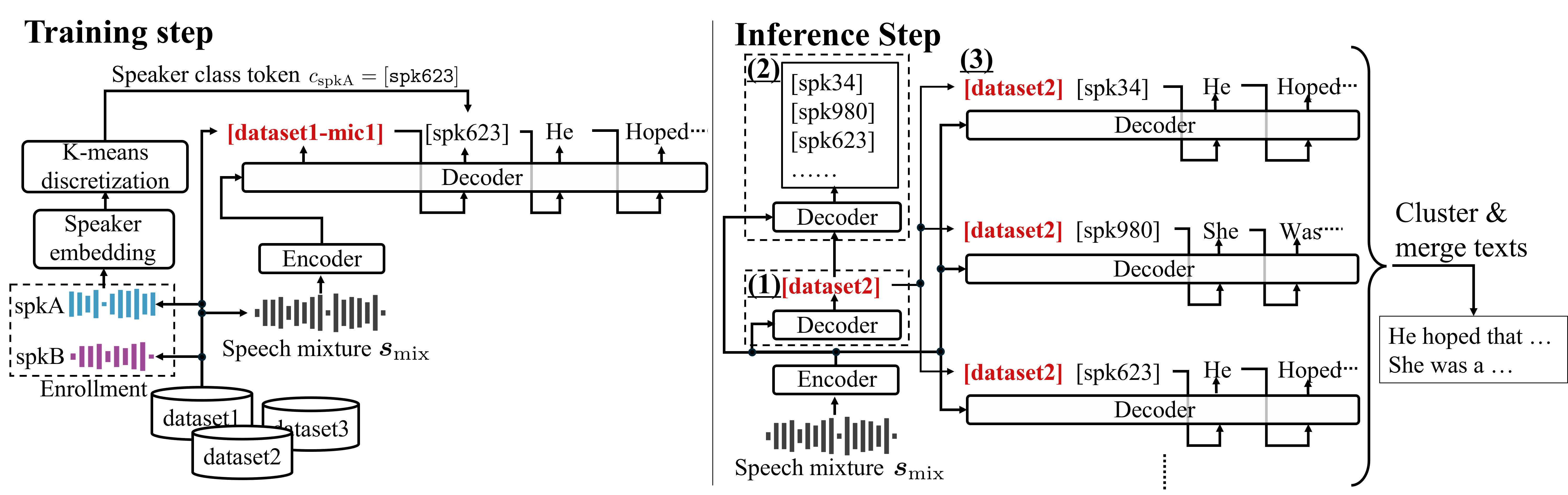}
  \caption{Training and inference of hypothesis clustering and merging (HCM) with metadata token prefixing. At inference, the model (1) estimates the metadata token $\hat{m}$, (2) estimates speaker class token candidates $\hat{c}_n$ (Eq.~(\ref{eq:hcm-mtp-spk})), and (3) lists hypotheses $\hat{\bm{y}}_n$ (Eq.~(\ref{eq:hcm-mtp-decode})).}
  \label{fig:proposed-full}
  \vspace{-4mm}
\end{figure*}
To adapt MT-ASR and other multi-talker speech understanding tasks to real-world scenarios, prior studies utilized multiple real-world speech corpora~\cite{bredin23interspeech, huang25kinterspeech, cornell26chime} for robust performance across diverse speakers and acoustic environments.
While HCM is expected to follow the same direction, this setup introduces an additional challenge: dataset-specific characteristics can substantially affect model behavior.
Such characteristics include recording conditions (e.g., distant microphones~\cite{notsofar1} or phones~\cite{godfrey1993switchboard}), conversation scenarios, and the granularity of transcription annotations. Their differences may introduce biases that lead to performance degradation.
A straightforward way to mitigate these differences is to normalize them, for example through text normalization.
However, the choice of normalization standards depends on the intended use case; for instance, fillers may be removed for linguistic analysis of meeting contents~\cite{notsofar1} but preserved for conversation analysis~\cite{using-uh-and-um,convanalysis-2}.
Therefore, relying on a single fixed normalization strategy limits the range of use cases of developed MT-ASR models.
When extending HCM to real-world scenarios, it is crucial to mitigate biases arising from dataset-specific characteristics while preserving the output flexibility to accommodate
dataset-specific design choices for different applications. 

In this work, we address the potential dataset-induced bias issues by extending HCM to improve MT-ASR performance on real multi-talker recordings.
Inspired by previous domain conditioning approaches~\cite{dalmia18chime, wu20jinterspeech} to mitigate biases from data characteristics, we propose metadata token prefixing (MTP) to improve HCM. 
Specifically, we prepend a numerical metadata token to each speaker-conditioned transcription during training. 
The metadata token categorically represents the source dataset and microphone characteristics of the input speech mixture. 
During inference, the model first performs unconditional decoding to estimate the most likely metadata token from the speech input. Conditioning on the selected metadata token, the model then follows the original HCM procedure to estimate speaker tokens and enumerate multiple hypotheses. 
With this metadata token, HCM is encouraged to perform both speaker class estimation and text decoding while accounting for data-specific characteristics~(see Fig.~\ref{fig:proposed-full}). 
Experiments on AMI~\cite{ami} and NOTSOFAR-1~\cite{notsofar1} as in-domain evaluations and ICSI~\cite{icsi} as an out-of-domain evaluation demonstrate that the proposed HCM-MTP consistently outperforms the conventional HCM in real-world MT-ASR.
These improvements are observed across evaluations using different text normalization schemes, indicating that HCM-MTP is robust to transcription standards that vary across various downstream applications. 

\section{Methodology}

This section describes the proposed approach for transcribing real multi-talker mixtures (Fig.~\ref{fig:proposed-full}). 
The core technical contribution, metadata token prefixing, aims to mitigate domain heterogeneity of training data, thus improving MT-ASR performance. 

\subsection{Preliminaries of Hypothesis Clustering and Merging}\label{ssec:hcm-original}
We adopt HCM as the multi-talker ASR method in this paper.
Prior work~\cite{hcm} has shown that it robustly transcribes multi-talker speech in a reference-free manner when the number of speakers is unknown. 
This section describes the training and inference procedures of HCM.

HCM is trained to jointly extract speaker-related information as discrete token from mixed speech and generate the transcription conditioned by the target speaker token.
The HCM training thus requires not only the speech mixture $\bm{s}_\mathrm{mix}$ but also a speaker class token $c_i$ as input to predict a transcription $\bm{t}_i$ of the target speaker $i$'s speech.
For example, a two-speaker training sample consists of a speech mixture $\bm{s}_{\mathrm{mix}}$, speaker class tokens $c_1$ and $c_2$, and their corresponding transcriptions $\bm{t}_1$ and $\bm{t}_2$ to form a dataset $\mathcal{D}$ as follows:
\begin{align}
    \mathcal{D} = \{(\bm{s}_{\mathrm{mix}}, (c_1, \bm{t}_1), (c_2, \bm{t}_2))\}. \label{eq:hcm-dataset-format}
\end{align}
The target sequence of HCM decoder is the per-speaker transcription $\bm{t}_i$ prefixed by the corresponding speaker token $c_i$, i.e., $\bm{y}_i \equiv [c_i, \bm{t}_i^\mathsf{T}]^\mathsf{T}$.
Specifically, the decoder is trained to solve the next token prediction task, maximizing the following log-likelihood $\mathcal{L}(\bm{y}_i; \bm{s}_\mathrm{mix})$:
\begin{align}
    \mathcal{L}(\bm{y}_i, \bm{s}_\mathrm{mix}) = \sum_j \log p(y_{i,j} \mid \bm{y}_{i,<j};\bm{s}_{\mathrm{mix}}) \label{eq:hcm-token-likelihood}
\end{align}
where $y_{i,j}$ denotes $j$-th element of target per-speaker transcription sequence $\bm{y}_i$.
In our experiments, as detailed in Sec.~\ref{ssec:model-setup}, we also introduce joint optimization by combining the next-token prediction objective in Eq.~(\ref{eq:hcm-token-likelihood}) with non-autoregressive decoding based on connectionist temporal classification (CTC)~\cite{hori2017acl, ctc}.

At inference time, the trained model first redundantly enumerates the top-$N$ most plausible speaker class tokens $\hat{c}_1, \hat{c}_2, \cdots, \hat{c}_N$ from the input mixture $\bm{s}_\mathrm{mix}$, where
\begin{align}
    \hat{c}_1, \hat{c}_2, \cdots, \hat{c}_N = \mathrm{TopN}(p(c\mid \bm{s}_{\mathrm{mix}})). \label{eq:speaker-estimation-orig}
\end{align}
These estimated tokens are subsequently used for hypothesis listing by the decoder to output the per-speaker hypothesis sequences $\{\hat{\bm{y}}_n\}$:
\begin{align}
    \hat{\bm{y}}_n = [\hat{c}_n, \hat{\bm{t}}^\mathsf{T}_n]^\mathsf{T} = \mathrm{Decoder}(\hat{c}_n;\bm{s}_{\mathrm{mix}}), \quad n = 1, \cdots, N. \label{eq:hcm-orig-decode}
\end{align}
Here, $\hat{\bm{t}}_n$ denotes the estimated text sequence in the $n$-th hypothesis. Note that this HCM inference does not require external speaker information such as $c$, which enables reference-free MT-ASR.
After enumerating $N$ transcription candidates $\{\hat{\bm{t}}_n\}$, we then cluster them with agglomerative hierarchical clustering (AHC)~\cite{ahc} solely in the text space with normalized text edit distance $\bar{d}_\mathrm{edit}$:
\begin{align}
    \bar{d}_{\mathrm{edit}}(\bm{t}_i, \bm{t}_j) = \frac{d_{\mathrm{edit}}(\bm{t}_i, \bm{t}_j)}{\max(\abs{\bm{t}_i}, \abs{\bm{t}_j})}. \label{eq:norm-edit-dist}
\end{align}
Since AHC does not require the number of clusters to be specified in advance, it also performs speaker number estimation in HCM\footnote{Instead, the predefined distance threshold in AHC controls the granularity of the resulting clusters.}.
After AHC, $\{\hat{\bm{t}}_n\}$ is partitioned into an automatically determined number of clusters. 
For each cluster $k$, the transcriptions assigned to the cluster are combined using ROVER~\cite{rover} to obtain the final merged hypothesis $\hat{\bm{t}}_{\mathrm{merged}, k}$. 
Each merged hypothesis corresponds to the transcription of one speaker in the input speech mixture $\bm{s}_\mathrm{mix}$. 
Repeating this process for all clusters yields the final set of speaker-wise transcriptions.

\subsection{Speaker Token Extraction for HCM Training}\label{ssec:speaker-token-in-hcm}
During training, we follow the procedure of extracting the speaker class token described in previous work~\cite{hcm} (Fig.~\ref{fig:proposed-full}, left side).
First,
enrollment utterances corresponding to each speaker are fed into a speaker embedding model 
to obtain continuous speaker representations.
These embeddings are then discretized using a $k$-means clustering model.
The resulting cluster indices are then used as speaker class tokens $c_i$.
This discretization allows speaker information to be directly used as conditioning tokens in HCM training.

During training, enrollment utterances can be obtained from time-synchronized headset recordings where available, or by extracting segments where the target speaker is active in the speech mixture $\bm{s}_\mathrm{mix}$\footnote{When the extracted segments contain overlapped or truncated regions, word-level time alignment can be further used to obtain fine-grained single-speaker segments and their corresponding transcriptions.}.
We accommodate diverse dataset configurations by selecting the optimal pipeline for each source.
these procedural variations are treated as data characteristics addressed via metadata modeling in Sec.~\ref{ssec:hcm-mtp-proposal}.

\subsection{Metadata Token Prefixing in HCM}\label{ssec:hcm-mtp-proposal}
We introduce metadata token prefixing (MTP) to extend HCM for recognizing real multi-talker speech.
MTP prepends a metadata token $m$ to the original HCM target sequence.
For speaker $i$, the new target sequence is defined as
\begin{align}
    \bm{y}_i = [m, c_i, \bm{t}_i^\mathsf{T}]^\mathsf{T}.
\end{align}

As depicted in Fig.~\ref{fig:proposed-full}, the metadata token $m$ is an index that indicates the source condition of the input mixture $\bm{s}_{\mathrm{mix}}$, such as the dataset and microphone type.
When training HCM with MTP on multiple datasets, the two-speaker training dataset in Eq.~(\ref{eq:hcm-dataset-format}) is extended as
\begin{align}
    \mathcal{D}_\mathrm{combined}
    = \bigcup_m \mathcal{D}_m
    = \bigcup_m
    \{(\bm{s}_{\mathrm{mix}}, m, (c_1, \bm{t}_1), (c_2, \bm{t}_2))\}.
    \label{eq:hcm-mtp-dataset-form}
\end{align}
Training is performed in the same way as the original HCM.
That is, the decoder is trained to maximize the likelihood in Eq.~(\ref{eq:hcm-token-likelihood}) using the metadata-prefixed target sequence.

MTP is introduced to improve the adaptation of HCM to real-world data when training on combined datasets.
We consider training on multiple datasets for covering diverse speakers, recording environments, microphone setups, and conversational scenarios.
However, such datasets often differ not only in acoustic conditions but also in the procedures used to obtain speaker information $c_i$.
These differences can introduce dataset-wise biases during training and inference, which may degrade MT-ASR performance.
By providing the dataset and recording condition as a prefix token, MTP allows the model to explicitly condition on these differences.

The proposed HCM with MTP runs inference by adding only a single additional decoding step to the vanilla HCM, thereby introducing only $1/(N+1)$ computation cost relative to the vanilla HCM inference, as illustrated in Fig.~\ref{fig:proposed-full}.
The model first estimates the metadata token $\hat{m}$ that maximizes $p(m\mid \bm{s}_{\mathrm{mix}})$. 
Then the model selects top-$N$ candidates of the speaker tokens conditioned on $\hat{m}$:
\begin{align}
    \hat{c}_1, \hat{c}_2, \cdots, \hat{c}_N = \mathrm{TopN}(p(c\mid \hat{m};\bm{s}_{\mathrm{mix}})), \label{eq:hcm-mtp-spk}
\end{align}
which is a simple modification from Eq.~(\ref{eq:speaker-estimation-orig}).
After enumerating the speaker candidates, the model decodes the full hypothesis for each speaker estimate $\hat{c}_n$ to obtain the sequence $\hat{\bm{y}}$ as follows:
\begin{align}
    \hat{\bm{y}}_n = \mathrm{Decoder}(\hat{m}, \hat{c}_n;\bm{s}_{\mathrm{mix}}), \quad n = 1, \cdots, N. \label{eq:hcm-mtp-decode}
\end{align}
The listed transcription hypotheses $\{\hat{\bm{t}}_n\}_{n=1}^N$ are then reconciled by AHC based on normalized text edit distance (Eq.~(\ref{eq:norm-edit-dist})) and text hypothesis merging, as described in Sec.~\ref{ssec:hcm-original}.

\section{Experimental Setup}

\subsection{Dataset Setup}\label{ssec:dataset-setup}

We used AMI~\cite{ami}, NOTSOFAR-1~\cite{notsofar1}, and CHiME-6~\cite{chime6, chime5} to train HCM models for adaptation to real-world MT-ASR.
LibriMix~\cite{cosentino2020librimix} was used with the same arrangement as previous work~\cite{hcm} for pre-training described in Sec.~\ref{ssec:model-setup}.
All experiments were conducted with the monaural audio input condition.
For AMI and NOTSOFAR-1, we adopted (1) simulated mixtures created from recordings of individual headset microphones worn by each speaker (IHM), and (2) real far-field recordings from a single distant microphone (SDM) for training.
For CHiME-6, we adopted simulated monaural mixtures created from recordings of binaural microphones worn by each speaker (BMM). 
We used lhotse~\cite{lhotse} and DiCoW pipeline~\cite{polok2026csl} to obtain the two versions of AMI and NOTSOFAR-1 SDM.
We created NOTSOFAR-1 IHM and CHiME-6 BMM by normalizing each channel audio of each microphone recording and then mixing them into a monaural audio. 
Data split into training, validation, and evaluation followed the same protocol as in lhotse.
During training, the transcriptions were used without any text normalization.
This choice was made to avoid enforcing a single normalization standard across heterogeneous corpora and to preserve dataset-specific transcription criteria, such as whether conversational elements including fillers are retained.
Note that for NOTSOFAR-1 and CHiME-6, we removed non-text special tags (e.g., \texttt{<ST/>}, \texttt{<UNKNOWN/>}, \texttt{[laughs]}) from the ground-truth texts.

Each meeting recording was segmented into utterance groups~\cite{kanda21interspeech} using word-level timestamp information\footnote{The DiCoW recipe~\cite{polok2026csl} used word-level alignments to determine the truncation points in the transcriptions corresponding to truncated utterances.}, and the resulting segments were treated as input speech mixtures $\bm{s}_\mathrm{mix}$. 
Specifically, we used lhotse~\cite{lhotse} and the DiCoW recipe~\cite{polok2026csl} for data preparation and segmentation.
For the word-level timestamps of AMI and NOTSOFAR-1, we used the provided alignments.
For the CHiME-6, we processed sentence-level audio intervals by Qwen3-ForcedAligner~\cite{qwen3asr} to obtain the estimated word-level timestamps of target speakers' utterances. 
The segment length was restricted to at most 30 seconds to ensure that each segment had a reasonable interval.
As a result, the training partition contains approximately 76 hours for each AMI version, 36 hours for NOTSOFAR-1 SDM, 8 hours for NOTSOFAR-1 IHM, and 34 hours for CHiME-6 BMM.

We adopted different strategies to extract speaker information $c_i$ in Eq.~(\ref{eq:hcm-mtp-dataset-form}) across datasets.
For AMI and NOTSOFAR-1, we utilized the corresponding individual headset microphone recordings of the target speaker to get single-speaker speech with suppressed cross-talk. For CHiME-6, we used the individual binaural microphone recordings of the target speaker since there were no close-talk recordings. All datasets used word-level time alignments to identify regions where the target speaker was actively speaking. 
We then extracted those speech segments and concatenated them to form the enrollment utterance for extracting speaker class token $c_i$ in Eq.~(\ref{eq:hcm-mtp-dataset-form}).
We followed the same procedure and parameter settings for extracting $c_i$ from enrollment utterances as in previous work~\cite{hcm}.

To prepare HCM-MTP train samples in Eq.~(\ref{eq:hcm-mtp-dataset-form}), we assigned a metadata token $m$ to each sample from six tokens: \texttt{[m1]}-\texttt{[m6]}.
\texttt{[m1]}-\texttt{[m4]} were assigned to AMI IHM, AMI SDM, NOTSOFAR-1 IHM, and CHiME-6 BMM, respectively.
\texttt{[m5]} and \texttt{[m6]} were assigned to NOTSOFAR-1 SDM.
According to the recording room and microphone geometry\footnote{\url{https://www.chimechallenge.org/challenges/chime8/task2/data\#experimental-setup}}, samples with $\bm{s}_{\mathrm{mix}}$ recorded by ``plaza'' or ``rockfall'' microphones were assigned $m = \texttt{[m5]}$, whereas those recorded with other microphones were assigned $m = \texttt{[m6]}$.

\subsection{Model and Training Setup}\label{ssec:model-setup}
We employed attention-based encoder-decoder (AED) with a frozen WavLM-Large~\cite{wavlm} frontend (WavLM-AED) as a backbone. 
WavLM-AED has a Conformer encoder with 12 blocks, each with 4 attention heads and a hidden size of 2048 in the linear layers.
The decoder is a Transformer with 6 blocks, where each block also has 4 attention heads and a hidden size of 2048.

Multiple WavLM-AED models were trained in up to two stages, namely pre-training and fine-tuning, using different combinations of training datasets.
In both stages, we jointly optimized CTC/attention decoding objectives~\cite{hori2017acl}, using the Adam optimizer (learning rate $1 \times 10^{-3}$, weight decay $1 \times 10^{-6}$). 
Pre-training was conducted for 40 epochs with 50 million batch-bin elements, followed by fine-tuning for 25 epochs with 32 million batch-bin elements.
Texts were tokenized using byte pair encoding (BPE) during both training and inference.

During HCM inference, we used the checkpoint obtained by averaging the weights ranked by next-token prediction accuracy of target speaker's transcription on the validation set. 
For models after first-stage training, we averaged the top 10 epoch checkpoints, while for models after second-stage fine-tuning, we averaged the top 5 epochs. 
We enumerated $N = 20$ transcription hypotheses for each input mixture.
The models did not utilize CTC outputs during decoding in Eq.~(\ref{eq:hcm-orig-decode}), (\ref{eq:hcm-mtp-decode}).
Clustering and merging were performed using AHC based on normalized edit distance, followed by ROVER. The AHC threshold was set to 0.5 for all experiments.
Text sequences in hypotheses were normalized before clustering.
The normalization strategy depended on the evaluation setup, as explained in Sec. \ref{ssec:eval-setup}.
Reference texts were also normalized with the same setup in each evaluation.

\begin{table}[t]
    \centering
    \caption{Utterance-group WER~(\%) of hypothesis clustering merging (HCM) on different datasets under four text normalization (Text Norm.) setups: 
`C8' follows the CHiME-8 NOTSOFAR-1 challenge; 
`C8+Fillers' is a variant of C8 where filler removal is disabled; 
`Basic' uses Whisper's basic normalizer; 
`None' applies no text normalization except for removing non-text special tags. AMI does not have segments containing more than five speakers.}
    \vspace{-2mm}
    \label{tab:multi-dataset-hcm}
    
    \setlength{\tabcolsep}{1.7mm}{
    \begin{tabular}{l l | ccccc | c}
    \toprule
        & & \multicolumn{5}{c|}{\# of speakers in segments} & \\
        \cmidrule{3-7}
        Method & Text Norm. & 1 & 2 & 3 & 4 & $\geq 5$ & All \\
    \midrule

        \multicolumn{8}{l}{\textbf{AMI}} \\
    \midrule
        HCM     & \multirow{2}{*}{C8}         & 16.4 & 31.9 & 50.4 & 68.7 & -- & 40.0 \\
        HCM-MTP &                             & \textbf{15.8} & \textbf{23.1} & \textbf{34.5} & \textbf{51.7} & -- & \textbf{29.7} \\
        HCM     & \multirow{2}{*}{C8+Fillers} & 17.5 & 30.8 & 48.4 & 64.8 & -- & 40.7 \\
        HCM-MTP &                             & \textbf{17.3} & \textbf{23.7} & \textbf{33.5} & \textbf{49.6} & -- & \textbf{30.9} \\
        HCM     & \multirow{2}{*}{Basic}      & 18.0 & 31.1 & 48.7 & 64.9 & -- & 41.0 \\
        HCM-MTP &                             & \textbf{17.6} & \textbf{23.8} & \textbf{33.8} & \textbf{49.9} & -- & \textbf{31.2} \\
        HCM     & \multirow{2}{*}{None}       & 23.3 & 35.3 & 52.4 & 67.9 & -- & 44.9 \\
        HCM-MTP &                             & \textbf{22.8} & \textbf{28.6} & \textbf{38.2} & \textbf{53.9} & -- & \textbf{35.7} \\
    \midrule

        \multicolumn{8}{l}{\textbf{NOTSOFAR-1}} \\
    \midrule
        HCM     & \multirow{2}{*}{C8}         & 14.7 & 40.4 & 67.7 & 86.2 & 102.2 & 66.7 \\
        HCM-MTP &                             & \textbf{13.9} & \textbf{30.4} & \textbf{52.0} & \textbf{64.3} & \textbf{84.2} & \textbf{52.3} \\
        HCM     & \multirow{2}{*}{C8+Fillers} & 14.6 & 41.1 & 65.3 & 82.9 & 99.6 & 66.5 \\
        HCM-MTP &                             & \textbf{13.9} & \textbf{31.0} & \textbf{50.7} & \textbf{64.0} & \textbf{84.0} & \textbf{53.4} \\
        HCM     & \multirow{2}{*}{Basic}      & 15.3 & 41.6 & 66.0 & 83.4 & 100.2 & 67.1 \\
        HCM-MTP &                             & \textbf{14.9} & \textbf{31.9} & \textbf{51.7} & \textbf{64.7} & \textbf{84.8} & \textbf{54.3} \\
        HCM     & \multirow{2}{*}{None}       & 15.8 & 41.9 & 65.9 & 84.1 & 101.4 & 67.5 \\
        HCM-MTP &                             & \textbf{15.6} & \textbf{32.5} & \textbf{52.0} & \textbf{65.3} & \textbf{85.2} & \textbf{54.7} \\
    \midrule

        \multicolumn{8}{l}{\textbf{ICSI (out-of-domain)}} \\
    \midrule
        HCM     & \multirow{2}{*}{C8}         & \textbf{27.8} & 46.9 & 64.8 & 63.4 & 81.3 & 39.9 \\
        HCM-MTP &                             & \textbf{27.8} & \textbf{37.5} & \textbf{45.7} & \textbf{50.8} & \textbf{68.9} & \textbf{34.2} \\
        HCM     & \multirow{2}{*}{C8+Fillers} & \textbf{27.8} & 46.4 & 65.8 & 62.8 & 81.9 & 40.0 \\
        HCM-MTP &                             & 28.2 & \textbf{37.3} & \textbf{46.6} & \textbf{50.3} & \textbf{71.6} & \textbf{34.6} \\
        HCM     & \multirow{2}{*}{Basic}      & \textbf{28.5} & 47.2 & 66.3 & 63.1 & 82.6 & 40.7 \\
        HCM-MTP &                             & 28.8 & \textbf{38.2} & \textbf{47.5} & \textbf{51.1} & \textbf{71.7} & \textbf{35.3} \\
        HCM     & \multirow{2}{*}{None}       & \textbf{28.5} & 47.0 & 65.5 & 62.5 & 80.6 & 40.4 \\
        HCM-MTP &                             & 29.1 & \textbf{37.9} & \textbf{46.9} & \textbf{50.6} & \textbf{69.1} & \textbf{35.2} \\

    \bottomrule
    \end{tabular}
    }
    \vspace{-1mm}
\end{table}

\subsection{Evaluation Setup}\label{ssec:eval-setup}

We used AMI SDM, NOTSOFAR-1 SDM and ICSI~\cite{icsi} SDM to evaluate recognition performance on real multi-talker recordings.
ICSI SDM was used as an out-of-domain meeting evaluation set.
For the three datasets above, we evaluated recognition performance using the WER for utterance groups~\cite{kanda21interspeech} as discussed in Sec.~\ref{ssec:dataset-setup}.
Among all possible permutations of per-speaker hypotheses, the minimum WER was adopted as the final metric. When the estimated number of speakers exceeded the ground-truth number, redundant hypotheses with lower speaker class probabilities were discarded before computing WER, following previous work~\cite{hcm}. 
In Table~\ref{tab:ami-results}, we also reported time-constrained minimum-permutation WER (tcpWER) and time-constrained optimal reference combination WER (tcORC-WER)~\cite{neumann23chime}\footnote{we used 5-second collar setup and generated pseudo-time labels based on equally sized intervals.} for utterance groups towards a more comprehensive evaluation.

To analyze performance under different application-dependent transcription criteria, we evaluated WER using four text normalization setups.
The first setup, \textit{C8}, follows the CHiME-8 NOTSOFAR-1 Challenge normalization.
It removes fillers and reduces lexical and orthographic variations as much as possible, making it suitable for analyzing the linguistic content of meetings.
The second setup, \textit{C8+Fillers}, is based on \textit{C8} but disables filler removal.
This setup aims to evaluate whether conversational elements such as fillers and backchannels are preserved.
The third setup, \textit{Basic}, uses the Whisper's basic normalizer~\cite{whisper}\footnote{\url{https://github.com/openai/whisper/blob/main/whisper/normalizers/basic.py}}.
It removes only symbols such as hyphens, underscores, and parentheses, while preserving variations such as contractions.
The fourth setup, \textit{None}, applies no text normalization except for removing non-text special tags.
This setup retains punctuation and other corpus-specific transcription styles, thereby reflecting the original annotation characteristics of each corpus more directly.

\section{Results}

\begin{table}[t]
\centering
\caption{Confusion matrices of speaker counting accuracy (\%) by hypothesis clustering and merging (HCM) on AMI with CHiME-8 NOTSOFAR-1 challenge text normalization setup.}
\vspace{-2mm}
\label{tab:speaker_counting_confusion}
\setlength{\tabcolsep}{1.3mm}{
\begin{tabular}{@{}lcccccc}
\toprule
 & \multirow{2}{*}{\begin{tabular}[c]{@{}l@{}}Actual \# \\ of speakers\end{tabular}} & \multicolumn{5}{c}{Estimated \# of speakers} \\
\cmidrule(lr){3-7}
Method & & 1 & 2 & 3 & 4 & $\geq$5 \\
\midrule
\multirow{4}{*}{HCM}
 & 1 & \textbf{86.9} & 9.3 & 2.9 & 0.7 & 0.1 \\
 & 2 & 41.8 & 47.8 & 9.2 & 0.9 & 0.3 \\
 & 3 & 24.9 & 52.9 & 19.0 & 3.2 & 0.0 \\
 & 4 & 25.6 & 47.3 & 23.6 & 3.0 & 0.5 \\
\midrule
\multirow{4}{*}{HCM-MTP}
 & 1 & 85.7 & 11.2 & 2.1 & 0.7 & 0.2 \\
 & 2 & 19.9 & \textbf{63.6} & 14.0 & 2.2 & 0.3 \\
 & 3 & 4.8 & 46.4 & \textbf{41.2} & 7.7 & 0.0 \\
 & 4 & 1.5 & 34.0 & 49.8 & \textbf{13.3} & 1.5 \\
\bottomrule
\end{tabular}
}
\vspace{-3mm}
\end{table}

\begin{table}[t]
\centering
\caption{Confusion matrices of speaker counting accuracy (\%) by hypothesis clustering and merging (HCM) on AMI with no text normalization.}
\vspace{-2mm}
\label{tab:speaker_counting_confusion_none}
\setlength{\tabcolsep}{1.3mm}{
\begin{tabular}{@{}lcccccc}
\toprule
 & \multirow{2}{*}{\begin{tabular}[c]{@{}l@{}}Actual \# \\ of speakers\end{tabular}} & \multicolumn{5}{c}{Estimated \# of speakers} \\
\cmidrule(lr){3-7}
Method & & 1 & 2 & 3 & 4 & $\geq$5 \\
\midrule
\multirow{4}{*}{HCM}
 & 1 & \textbf{79.0} & 14.8 & 4.3 & 1.6 & 0.3 \\
 & 2 & 31.8 & 51.9 & 14.3 & 1.4 & 0.5 \\
 & 3 & 18.6 & 52.6 & 24.3 & 4.5 & 0.0 \\
 & 4 & 22.2 & 45.6 & 26.2 & 5.2 & 0.8 \\
\midrule
\multirow{4}{*}{HCM-MTP}
 & 1 & 75.4 & 17.9 & 4.9 & 1.3 & 0.6 \\
 & 2 & 13.4 & \textbf{61.5} & 19.8 & 4.4 & 0.8 \\
 & 3 & 2.3 & 42.3 & \textbf{43.7} & 10.7 & 1.0 \\
 & 4 & 0.8 & 29.4 & 50.4 & \textbf{15.3} & 4.0 \\
\bottomrule
\end{tabular}
}
\vspace{-3mm}
\end{table}

\begin{table*}[t]
\centering
\caption{Utterance-group WER (\%) of hypothesis clustering and merging (HCM) and other methods on AMI. HCM results reported WERs under CHiME-8 NOTSOFAR-1 challenge normalization setup. ``NSF'' and ``C6'' denote NOTSOFAR-1 and CHiME-6, respectively. 
``SSL'' means that the pre-training was conducted in a self-supervised manner.
``Sim.'' indicates that the training data were the simulated mixtures.
For HCM and HCM-MTP, the All column reports WER/tcpWER/tcORC-WER~\cite{neumann23chime}.
Values such as $\cdot^\ast$ were collected with a different utterance group configuration than ours, and these values penalize the redundant per-speaker hypotheses as insertion errors. 
The value with the dagger ($\cdot^\dag$) reported tcpWER with a 5-second collar for unsegmented full recordings.
The value with the double dagger ($\cdot^\ddag$) reported cpWER on segments of up to 20 seconds.
}
\vspace{-1.5mm}
\label{tab:ami-results}
{\renewcommand{\arraystretch}{1.2}
 \setlength{\aboverulesep}{0.0pt}
 \setlength{\belowrulesep}{0.0pt}
\resizebox{0.99\linewidth}{!}{%
\setlength{\tabcolsep}{1.3mm}{
\begin{tabular}{ l | l l l | l | cccc | c}
\toprule
\multirow{2}{*}{\begin{tabular}[c]{@{}l@{}}Model backbone \\ (\# of parameters)\end{tabular}} & \multirow{2}{*}{\begin{tabular}[c]{@{}l@{}}ASR / SSL \\ pre-training\end{tabular}} & \multirow{2}{*}{\begin{tabular}[c]{@{}l@{}}MT-ASR \\ pre-training\end{tabular}} &
& & \multicolumn{4}{c|}{ \# of speakers in segments} & \\
& & & Fine-tuning & Method
& 1 & 2 & 3 & 4 & All \\
\midrule
Logmel-AED~\cite{kanda21interspeech} (N/A) & $\times$ & 900K hrs (Sim.) & AMI (SDM) & SOT~\cite{kanda21interspeech} & 14.7 & 19.6 & 25.7 & 35.5 & 21.2${}^\ast$ \\
Whisper-small~\cite{whisper} (244M) & 680K hrs, ASR & $\times$ & AMI (SDM) & SOT~\cite{li23ointerspeech} & 14.9 & 27.0 & 45.7 & 68.9 & 32.9${}^\ast$ \\
Whisper-medium~\cite{whisper} (769M) & 680K hrs, ASR & $\times$ & AMI (SDM) & SOT~\cite{li23ointerspeech} & 12.3 & 21.6 & 36.8 & 62.2 & 26.8${}^\ast$ \\
\midrule
Whisper-large-v3-turbo~\cite{whisper} (809M) & \multicolumn{2}{l}{680K hrs, ASR} & LibriMix, AMI, NSF, Sim. & SE-DiCoW~\cite{polok2026sedicow} & - & - & - & - & 18.6${}^\dag$ \\
Phi-4-Multimodal~\cite{phi4-mm} (6B) & 680K hrs, ASR & $\times$ & AMI (SDM) & JEDIS-LLM~\cite{jedis-llm} & - & - & - & - & 23.1${}^\ddag$ \\
\midrule
\multirow{4}{*}{WavLM-AED (362M)} & \multirow{4}{*}{94K hrs, SSL} & LibriMix & $\times$ & HCM
& 47.3 & 64.4 & 88.1 & 106.8 & 74.5 \\
& & LibriMix, AMI & $\times$ & HCM
& \textbf{15.7} & 24.6 & 40.2 & 56.4 & 32.6 \\
\cmidrule{3-10}
& & \multirow{2}{*}{LibriMix}
 & \multirow{2}{*}{AMI, NSF, C6}
& HCM
& 16.4 & 31.9 & 50.4 & 68.7 & 40.0 / 40.5 / 35.9 \\
& & & & \textbf{HCM-MTP}
& 15.8 & \textbf{23.1} & \textbf{34.5} & \textbf{51.7} & \textbf{29.7 / 29.9 / 27.0} \\
\bottomrule
\end{tabular}
}}
}
\vspace{-2mm}
\end{table*}
\subsection{Main Results}

Table~\ref{tab:multi-dataset-hcm} summarizes the utterance-group WERs under different text-normalization setups.
HCM-MTP consistently reduced WER over the HCM baseline across all datasets and normalization setups.
Under the CHiME-8 NOTSOFAR-1 setup, it achieved relative WER improvements of 25.8\% (AMI), 21.6\% (NOTSOFAR-1), and 14.3\% (ICSI), with consistent trends across normalization setups.
These results validated that the proposed MTP performed effectively as enhancement of HCM in different transcription standards, covering various real-world conditions and speakers.

From Table \ref{tab:multi-dataset-hcm}, \ref{tab:speaker_counting_confusion} and \ref{tab:speaker_counting_confusion_none}, we observed that HCM-MTP provided larger MT-ASR performance gains for recordings containing multiple speakers.
On AMI, HCM-MTP yielded substantially larger relative WER reductions for multi-speaker segments than for single-speaker segments.
Under the C8 text normalization, the relative improvements compared to baseline HCM reached 26.6\%, 31.5\%, and 24.7\% for two-, three-, and four-speaker segments, respectively, whereas the improvement for single-speaker segments was 3.7\%.
A similar trend in the C8 setup was observed on in-domain NOTSOFAR-1 and out-of-domain ICSI\footnote{On NOTSOFAR-1, HCM-MTP reduced WER for segments with five or more speakers from 102.2\% to 84.2\% (C8 setup); the improved WER of 84.2\% still indicates that such many-speaker mixtures remain challenging.}.
The speaker counting accuracy on AMI, shown in Tables~\ref{tab:speaker_counting_confusion} and~\ref{tab:speaker_counting_confusion_none}, further showed a similar trend.
As shown in Table~\ref{tab:speaker_counting_confusion} under C8 normalization, the proposed method slightly degraded the accuracy for single-speaker segments but improved the accuracy for segments containing multiple speakers.
These results suggest that MTP enables HCM to more effectively identify the number of speakers present in the input speech mixture $\bm{s}_\mathrm{mix}$ by enumerating speaker class tokens $\hat{c}_n$ based on Eq.~(\ref{eq:hcm-mtp-spk}).
This capability allows the subsequent transcription stage to account for a larger number of speakers more accurately, leading to improved ASR performance in multi-speaker conditions.
In contrast, vanilla HCM tended to underestimate the number of speakers in real-world scenarios, possibly because metadata information was implicitly entangled with the enumerated speaker class tokens.
This entanglement may prevent the tokens from functioning as pure speaker tags.

The improvement of HCM-MTP for multi-speaker segments was also observed under different text normalization setup.
The consistent trend across Tables~\ref{tab:speaker_counting_confusion} and~\ref{tab:speaker_counting_confusion_none} suggests that HCM-MTP robustly improves speaker counting across application-dependent transcription standards.

\subsection{Comparison to Other Models and Reports}
Table~\ref{tab:ami-results} compares our AMI results under C8 normalization setup to simple domain-adapted models and other models reported in the literatures.
We observed that HCM-MTP model after second-stage fine-tuning achieved a lower WER (29.7\%) than models pretrained on LibriMix (74.5\%) or LibriMix + AMI (32.6\%).
This result suggests that we effectively adapted HCM to real-world data by combining multiple datasets and introducing MTP, compared to the model which used only AMI as real-world speech mixtures during training.

Table~\ref{tab:ami-results} additionally reports MT-ASR metrics from other literature using larger numbers of parameters and training data.
We plan to improve HCM-MTP with stronger backbone models and larger-scale datasets, following directions explored by these reports and other recent MT-ASR work with progressive performance improvements~\cite{polok2026sedicow, kanda21interspeech, li23ointerspeech, jedis-llm}.

\section{Conclusion}
We proposed metadata token prefixing (MTP) to improve the adaptation of hypothesis clustering and merging (HCM) to real-world multi-talker speech recognition for various downstream use cases.
Such adaptation requires training on combined datasets from multiple real multi-talker corpora to achieve robustness across diverse speakers, acoustic environments, and conversational scenarios.
However, this training setup can introduce biases from heterogeneous data characteristics, potentially degrading MT-ASR performance.
MTP addresses this issue by prefixing metadata tokens to the target and hypothesis sequences, enabling HCM to account for dataset-specific characteristics during speaker estimation and text decoding.
Experimental results on AMI, NOTSOFAR-1, and out-of-domain ICSI showed that MTP consistently improved HCM performance across different numbers of speakers in real-world scenarios.
These improvements were also observed under different text normalization setups, indicating the HCM-MTP capability to transcribe faithfully to the requirements from various downstream use cases.
Future work will explore finer-grained metadata representations in either discrete or continuous forms, such as acoustic, conversational attributes and text normalization applied to target transcripts. Furthermore we are going to apply MTP to larger-scale HCM training to boost the overall MT-ASR performance.

\section{Generative AI Use Disclosure}
Authors used GPT-5.5\footnote{\url{https://chatgpt.com}} for polishing language contents and LaTeX formatting of this manuscript.
All the scientific content, including the research ideas, methodology formulation, experimental design, implementation, and results was fully developed, organized, and verified solely by the authors.
The authors take the full responsibility for the content of this manuscript.

\bibliographystyle{IEEEtran}
\bibliography{IEEEabrv,mybib-cited}

\end{document}